\documentclass[preprint,pra,showpacs,nofootinbib]{revtex4-1}  

\usepackage{amsmath,amssymb,amsthm}
\usepackage[mathscr]{euscript}
\usepackage{graphicx}  
\usepackage{float}
\usepackage{dcolumn}   
\usepackage{bm}        
\usepackage{subfig}    
\usepackage{hyperref}  

\newcommand{\bea}{\begin{eqnarray}}
\newcommand{\eea}{\end{eqnarray}}
\newcommand{\beq}{\begin{equation}}
\newcommand{\eeq}{\end{equation}}

\begin{document}

\title{Asymmetric entanglement generation in de Sitter spacetime: The role of clock rates}
\author{  Yao Jin\footnote{Corresponding author. 616969274@qq.com, yaojin@gyu.edu.cn} }
\affiliation{School of Science,
Guiyang University,  Guiyang, Guizhou 550005, China}


\begin{abstract}
In the framework of open quantum systems, we analyze the dynamical evolution of two two-level probe atoms
with different transition frequencies and different clock rates coupled to a conformal massless scalar field
in the de Sitter-invariant vacuum. The different clock rates arise from the different radial positions with
respect to an inertial observer, which also give the two atoms different effective temperatures $T_1$ and
$T_2$. Our results show that, to maximize the correlation-dependent state-evolution coefficients and thereby
to generate entanglement through the vacuum-fluctuated field with the largest concurrence, the transition
frequencies $\omega_1$, $\omega_2$ of the two atoms and their position-dependent clock-rate factors
$\gamma_1=d\tau_1/dt$, $\gamma_2=d\tau_2/dt$ should satisfy $\omega_1\gamma_1=\omega_2\gamma_2\equiv\omega_0$.
Although the relation between the correlation-dependent coefficients and the proper spatial separation $d$
of the atoms depends on the separation direction, it becomes independent of the direction when the
separation is much smaller than the de Sitter radius. The equivalent Minkowski description does not
use the local effective temperature and separation. Notably, the dynamics of the atoms in this case is
identical to that of two atoms with the same frequency $\omega_0$ separated by the dilated distance
$d/\gamma_1$ in Minkowski spacetime at the reduced temperature $\gamma_1T_1=\gamma_2T_2$, which equals the
Gibbons--Hawking temperature.
\end{abstract}

\maketitle

\section{Introduction}

De Sitter spacetime, which has the same degree of symmetry as Minkowski spacetime, has drawn great attention
over recent decades. It is central to modern cosmology. Observations and inflationary models suggest that the
universe tends toward de Sitter geometry at both asymptotic ends of its history, and there may even be a
holographic dual description of de Sitter quantum gravity in terms of a conformal field theory at timelike
infinity~\cite{Strominger01a,Strominger01b}.
In a seminal work, Gibbons and Hawking~\cite{Gibbons77} showed that a freely falling detector absorbs a
particle of energy $E$ and emits one with a probability ratio $e^{-2\pi E\sqrt{3/\Lambda}}$, where $\Lambda$
is the cosmological constant. This means that the detector perceives an isotropic thermal radiation
background at the Gibbons--Hawking temperature $T_{\mathrm{GH}}=\frac{1}{\pi}\sqrt{\frac{\Lambda}{12}}$.
Since then, this thermal character has been studied in many ways, such as by embedding four-dimensional de
Sitter spacetime into a five-dimensional flat spacetime~\cite{Deser97}, by describing detector thermalization
within open quantum systems~\cite{Yu11}, and through a variety of related physical
effects~\cite{Narnhofere96,Hutasoit09,Henry10,Zhu08,Zhou10,Tian13,Oshita14,Hu13,Huang17,Tian14,Zhou}. They
cover the spontaneous excitation rate~\cite{Zhu08}, the Lamb shift~\cite{Zhou10}, the geometric phase of
static and freely falling detectors~\cite{Tian13}, the Brownian motion of a particle coupled to vacuum
fluctuations in de Sitter spacetime~\cite{Oshita14}, the entanglement of two identical detectors of equal
effective temperature~\cite{Hu13,Huang17}, the Casimir--Polder force between two identical atoms of equal
effective temperature~\cite{Tian14}, and the interaction potential of two static identical detectors of
equal effective temperature~\cite{Zhou}.

The temperature registered by a detector is determined by its trajectory. A pointlike freely falling detector thermalizes
as if it were immersed in a thermal bath at the Gibbons--Hawking temperature $T_{\mathrm{GH}}$. For a static
detector, the effective temperature is $T_S=\sqrt{T_{\mathrm{GH}}^2+T_U^2}$, where $T_U$ is the Unruh
temperature associated with its intrinsic acceleration. Both the local effective temperature and the
clock-rate factor of the static detector are radial-position dependent. For a pair of detectors with the same effective temperature and the same transition frequency, it has been
found that their dynamics differs from that of the same detectors in Minkowski spacetime at the same
effective temperature~\cite{Hu13,Huang17,Tian14,Zhou}. The de Sitter and the thermal Minkowski problems
are therefore not equivalent at equal temperature. However,
the dynamics of detectors with different local temperatures and different clock-rate factors has not yet
been analyzed. Is it possible to generate correlations using such detectors? Does there exist the same
dynamics in Minkowski spacetime with a proper temperature, proper detectors and a proper separation?

To address the first question, we first recall the open-quantum-system
approach~\cite{Lindblad,Lindblad2,open} to analyze the behavior of such detectors. We should note that, since the
clock-rate factors are different, a unified time is required in the master equation. The
Kossakowski--Lindblad (K-L) equation has recently been generalized to a general stationary
spacetime~\cite{Soares2022}. We begin by reviewing the general K-L equation and then use the coordinate time
as the unified time to study the evolution of a pair of two-level atoms.

\section{Evolution of two probe two-level atoms with different clock rates in curved spacetime}

We assume that initially the atoms and the environment are uncorrelated. The total initial state is given by \(\rho_{\text{tot}}(0)=\rho(0)\otimes|0\rangle\langle 0|\), where \(|0\rangle\) denotes the vacuum state of the scalar fields, and \(\rho(0)\) is the initial state of the two-atom system.
In the interaction picture with respect to the unified coordinate time, the joint state evolves as
\begin{equation}\label{eq:vN}
\frac{d}{dt}\rho_{\rm tot}(t)=-i\bigl[H_I(t),\rho_{\rm tot}(t)\bigr],
\end{equation}
with the monopole interaction
\begin{equation}\label{eq:HI}
H_I(t)=\mu\sum_{a=1}^{2}\gamma_a\,m^{(a)}(t)\otimes\Phi(t,\mathbf{x}_a),
\qquad
m^{(a)}(t)=\sigma^{+(a)}e^{i\omega_a \tau_a}+\sigma^{-(a)}e^{-i\omega_a \tau_a},
\end{equation}
where $t$ denotes the unified coordinate time, $\tau_a$ denotes the proper time of atom $a$, $\gamma_a=d\tau_a/dt$ denotes the clock-rate factor at the position
of atom $a$, and $\omega_a$ denotes the transition frequency of atom $a$. In stationary spacetime background, $\tau_a=\gamma_a t$, and therefore $\omega_a \tau_a=\omega_a \gamma_a t$. Starting from the uncorrelated state
$\rho_{\rm tot}(0)=\rho(0)\otimes|0\rangle\langle0|$ and keeping terms up to
$O(\mu^2)$, the Born approximation replaces $\rho_{\rm tot}$ by
$\rho\otimes|0\rangle\langle0|$ and the Markov approximation replaces the memory
kernel by its full time integral. Hence
\begin{equation}\label{eq:redfield}
\frac{d\rho}{dt}=-\int_0^\infty\!du\,\mathrm{Tr}_B
\bigl[H_I(t),\bigl[H_I(t-u),\rho(t)\otimes|0\rangle\langle0|\bigr]\bigr]\;.
\end{equation}
Inserting \eqref{eq:HI} into \eqref{eq:redfield}, the generalized Kossakowski-Lindblad master equation~\cite{Soares2022} with respect to a unified coordinate time \(t\) is given as:
\begin{equation}\label{master}
\frac{\partial\rho(t)}{\partial t}
= -i\left[H_{\rm eff},\,\rho(t)\right]+\mathcal{L}[\rho(t)]\,,
\end{equation}
with the effective Hamiltonian
\begin{equation}
H_{eff} = -\frac{i}{2}\sum_{a,b=1}^2\sum_{i,j=1}^3
H_{ij}^{(ab)}\sigma_i^{(a)}\sigma_j^{(b)}\,,
\end{equation}
and the dissipator is
\begin{equation}
\mathcal{L}[\rho]
= \frac{1}{2} \sum_{a,b=1}^2\sum_{i,j=1}^3
C_{ij}^{(ab)}
\left[2\sigma_j^{(b)}\rho\sigma_i^{(a)}
-\sigma_i^{(a)}\sigma_j^{(b)}\rho
-\rho\sigma_i^{(a)}\sigma_j^{(b)}\right]\,.
\end{equation}

The coefficients \(C_{ij}^{(ab)}\) and \(H_{ij}^{(ab)}\) are determined by the Fourier and Hilbert transforms of the field correlation functions.
The coefficients \(C_{ij}^{(ab)}\) are
\begin{equation}\label{Cij}
C_{ij}^{(ab)}
= A^{(ab)}\delta_{ij}
- iB^{(ab)}\epsilon_{ijk}\delta_{3k}
- A^{(ab)}\delta_{3i}\delta_{3j}\,,
\end{equation}
with
\begin{equation}\label{Acoef}
A^{(ab)} = \frac{\mu^2}{4}\left[\mathcal{G}^{(ab)}(\omega_a,\omega_b) + \mathcal{G}^{(ab)}(-\omega_a,-\omega_b)\right]\,,
\end{equation}
\begin{equation}\label{Bcoef}
B^{(ab)} = \frac{\mu^2}{4}\left[\mathcal{G}^{(ab)}(\omega_a,\omega_b) - \mathcal{G}^{(ab)}(-\omega_a,-\omega_b)\right],
\end{equation}
and
\begin{equation}\label{fourierG}
\mathcal{G}^{(ab)}(\pm\omega_a,\pm\omega_b)
= e^{\pm i(\omega_a\gamma_a-\omega_b\gamma_b)t_a}\,
\gamma_a\gamma_b\int_{-\infty}^{\infty} d(\Delta t)\,
e^{\pm i\omega_b\gamma_b \Delta t}\,G^{(ab)}(x_a,x_b)
\end{equation}
with \(\Delta t\equiv t_a-t_b\), $\gamma_a \equiv \frac{d\tau_a}{dt}$ and $\gamma_b \equiv \frac{d\tau_b}{dt}$. Here $G^{(ab)}(x_a,x_b)
= \langle\Phi(t_a,\mathbf{x}_{a})\Phi(t_b,\mathbf{x}_b)\rangle$ denotes the Wightman function. For \(\omega_a\gamma_a\neq\omega_b\gamma_b\) the state evolution coefficients oscillate as \(e^{\pm i(\omega_a\gamma_a-\omega_b\gamma_b)t}\). To maximize the correlation dependent coefficients $\mathcal{G}^{(12)}$ and $\mathcal{G}^{(21)}$, we now fix the transition frequencies of the two atoms by
\begin{equation}\label{freqchoice}
\omega_1\gamma_1=\omega_2\gamma_2\equiv\omega_0\,,
\end{equation}
which is precisely the condition for the phase factors in \eqref{fourierG} to be one, so that every block of \eqref{master} is time independent and the generator is Markovian.
\section{Dynamics of a pair of two-level atoms with different clock rates in de Sitter spacetime}
De Sitter spacetime can be represented as the hyperboloid
\begin{align}
z_0^2 - z_1^2 - z_2^2 - z_3^2 - z_4^2 = -\alpha^2,
\end{align}
embedded in five-dimensional Minkowski space with the metric
\begin{align}
ds^2 = dz_0^2 - dz_1^2 - dz_2^2 - dz_3^2 - dz_4^2 .
\end{align}
Here $\alpha = \sqrt{3/\Lambda}$. The two probe atoms are assumed to be at different spatial positions relative to an inertial observer in de Sitter spacetime. Therefore, we work in the static frame with the origin of the coordinates corresponding to an inertial observer.
Through the parametrization
\begin{align}
z_0 &= \sqrt{\alpha^2 - r^2}\sinh(t/\alpha), \nonumber\\
z_1 &= \sqrt{\alpha^2 - r^2}\cosh(t/\alpha), \nonumber\\
z_2 &= r\cos\theta, \nonumber\\
z_3 &= r\sin\theta\cos\varphi, \\
z_4 &= r\sin\theta\sin\varphi, \nonumber
\end{align}
the static de Sitter metric is obtained as
\begin{align}
ds^2 = \left(1 - \frac{r^2}{\alpha^2}\right) dt^2
      - \left(1 - \frac{r^2}{\alpha^2}\right)^{-1} dr^2
      - r^2 d\theta^2
      - r^2 \sin^2\theta\, d\varphi^2 .
\label{de-Sitter-metric}
\end{align}
A static atom has the intrinsic acceleration
\begin{equation}\label{properaccel}
a=\frac{r}{\alpha^2}\left(1-\left(\frac{r}{\alpha}\right)^{2}\right)^{-1/2}
=\frac{1}{\alpha}\,\frac{r}{\alpha}\left(1-\left(\frac{r}{\alpha}\right)^{2}\right)^{-1/2}\;,
\end{equation}
which depends on its radial coordinate $r$.
The proper spatial distance \(d\) between the two atoms at the same instant of coordinate time satisfies
\begin{equation}\label{d}
\cos\left(\frac{d}{\alpha}\right)
=
\sqrt{1-\left(\frac{r_1}{\alpha}\right)^{2}}\,
\sqrt{1-\left(\frac{r_2}{\alpha}\right)^{2}}
+
\frac{r_1}{\alpha}\frac{r_2}{\alpha}\cos\vartheta
\end{equation}
with
\begin{equation}
\cos\vartheta=\cos\theta_1\cos\theta_2
+\sin\theta_1\sin\theta_2\cos(\phi_1-\phi_2).
\end{equation}
In de Sitter invariant vacuum~\cite{Allen85,Polarski89,Galtsov}, the field correlation function has the form
\begin{align}
\langle \Phi(x)\Phi(x')\rangle=-\frac{1}{4\pi^2}\Big[(z_0-z'_0-i\epsilon)^2-\sum_{i=1}^4(z_i-z'_i)^2\Big]^{-1}\;.
\end{align}
After the parametrization, the Wightman function becomes
\begin{equation}\label{green}
G^{(ab)}(x_a, x_b)
= \langle\Phi(t_a,\mathbf{x}_{a})\Phi(t_b,\mathbf{x}_b)\rangle = \frac{1}{8\pi^2\alpha^2} \frac{1}{\mathcal{D}(x_a,x_b)}\,,
\end{equation}
with the denominator
\begin{equation}
\mathcal{D}(x_a,x_b) = 1
-\sqrt{1-\left(\frac{r_a}{\alpha}\right)^{2}}\sqrt{1-\left(\frac{r_b}{\alpha}\right)^{2}}
\cosh\left(\frac{t_a-t_b-i\epsilon}{\alpha}\right)
-\frac{r_a}{\alpha}\frac{r_b}{\alpha} \cos\vartheta\,,
\end{equation}

The local redshift factors are defined as
\begin{equation}
\kappa_1 = \alpha \sqrt{1-\left(\frac{r_1}{\alpha}\right)^{2}}, \qquad
\kappa_2 = \alpha \sqrt{1-\left(\frac{r_2}{\alpha}\right)^{2}},
\end{equation}
and the proper times of the atoms are related to the unified coordinate time \(t\) by \(\tau_a = \gamma_a t\), where the clock-rate factors are
\begin{equation}
\gamma_1 = \frac{d\tau_1}{dt} = \frac{\kappa_1}{\alpha}
= \sqrt{1-\left(\frac{r_1}{\alpha}\right)^{2}}, \qquad
\gamma_2 = \frac{d\tau_2}{dt} = \frac{\kappa_2}{\alpha}
= \sqrt{1-\left(\frac{r_2}{\alpha}\right)^{2}}.
\end{equation}

\begin{figure}[htbp]
\includegraphics[height=3.1in, keepaspectratio]{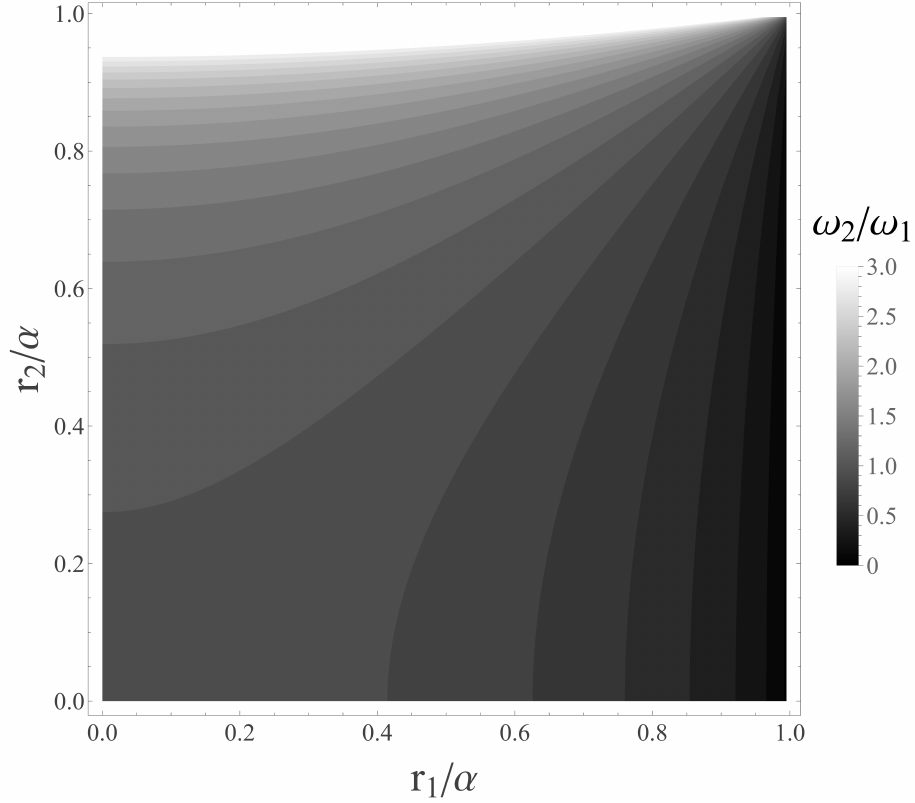}
\caption{ $\omega_2/\omega_1$ as function of $r_1$ and $r_2$.
}\label{p1}
\end{figure}

The effective temperatures of the two atoms become $T_1=\frac{1}{2\pi\kappa_1}=\frac{1}{2\pi\gamma_1\alpha}=\frac{T_{\mathrm{GH}}}{\gamma_1}$, $T_2=\frac{T_{\mathrm{GH}}}{\gamma_2}$. 
Eq.~(\ref{freqchoice}) can be expressed in terms of the local redshift factors, and therefore it coincides with the Tolman condition~\cite{Tolman1,Tolman2}
$
\omega_1\kappa_1=\omega_2\kappa_2\,
$,
i.e. \(\omega_a/\sqrt{1-(r_a/\alpha)^2}\) takes the same value for both atoms, and both atoms oscillate with the same coordinate frequency \(\omega_a\gamma_a=\omega_0\).
Two consequences should be recorded: (i) for identical atoms, \(\omega_1=\omega_2\), the condition forces \(\gamma_1=\gamma_2\), hence \(r_1=r_2\), so that an identical pair can only be separated angularly in order to obtain the largest correlation-dependent state evolution coefficients. (ii) for a radially separated pair the proper frequencies must differ, the second atom should be chosen with proper frequency in relation with that of the first atom as
\begin{equation}
\frac{\omega_2}{\omega_1}=\frac{\gamma_1}{\gamma_2}
=\sqrt{\frac{1-(r_1/\alpha)^2}{1-(r_2/\alpha)^2}}\;.
\end{equation}
To show the optimal transition frequency choice of the atoms, we plot the ratio of the frequencies of the two atoms $\omega_2/\omega_1$ as functions of their radial position factors $r_1/\alpha$, $r_2/\alpha$ in de Sitter spacetime in Fig.~(\ref{p1}).
Results show that to maximize the correlation-dependent state evolution coefficients, the frequencies should be chosen properly with $\omega_2/\omega_1$ ranging from $0$ to infinity. When the first atom is placed at $r_1/\alpha\to0$, the frequency of the second atom increases with its radial coordinate $r_2/\alpha$. $\omega_2=\omega_1$ when $r_2/\alpha=r_1/\alpha\rightarrow0$. While $\omega_2/\omega_1\rightarrow\infty$ when $r_2/\alpha\rightarrow1$. When the first atom is placed near the cosmological horizon, $r_1/\alpha\to1$, the frequency of the second atom decreases rapidly to zero as its radial position decreases from the horizon to zero.

With \eqref{freqchoice} the phases in \eqref{fourierG} are one and the state evolution coefficients reduce to the single-frequency transforms
\begin{equation}\label{Gres}
\mathcal{G}^{(ab)}(\pm\omega_0)
\equiv \gamma_a\gamma_b\int_{-\infty}^{\infty}d(\Delta t)\,
e^{\pm i\omega_0 \Delta t}\,G^{(ab)}(\Delta t),
\end{equation}
and every coefficient below is a function of \(\omega_0\) alone, since \(\kappa_a\omega_a=\alpha\omega_0\) for both atoms and all Planck factors reduce to the single factor \(\coth(\pi\alpha\omega_0)\). The Hilbert transform then becomes
\begin{equation}\label{Hilbert}
\mathcal{K}^{(ab)}(\lambda)
= \frac{P}{\pi i}\int_{-\infty}^{\infty} d\omega
\frac{\mathcal{G}^{(ab)}(\omega)}{\omega-\lambda}\,,
\end{equation}
where \(P\) denotes the Cauchy principal value and \(\mathcal{G}^{(ab)}(\omega)\) is \eqref{Gres} at frequency \(\omega\). Replacing \(\mathcal{G}^{(ab)}\) with \(\mathcal{K}^{(ab)}\) yields the corresponding coefficients \(H_{ij}^{(ab)}\) of the Lamb shift term, which is neglected in the present work.

Evaluating \eqref{Gres} with the Wightman function \eqref{green}, the cross-correlation coefficients are calculated as
\begin{equation}\label{crosscorr}
\mathcal{G}^{(12)}(\pm \omega_0)
=\mathcal{G}^{(21)}(\pm \omega_0)
=
\frac{1}{4\pi\alpha} \frac{\sin(\alpha\omega_0 \chi_{12})}{\sinh\chi_{12}}
\Big[ \coth(\pi\alpha\omega_0) \pm 1 \Big],
\end{equation}
with the effective geodesic parameter for the cross-correlations being
\begin{equation}\label{chi}
\chi_{12} = \operatorname{arcosh}\!\left( \frac{\alpha^2 - r_1 r_2 \cos\vartheta}{\kappa_1 \kappa_2} \right)
= \operatorname{arcosh}\!\left( \frac{1-\dfrac{r_1}{\alpha}\dfrac{r_2}{\alpha}\cos\vartheta}{\gamma_1\gamma_2} \right),
\end{equation}
and the self-correlation coefficients are
\begin{equation}\label{selfcorr}
\mathcal{G}^{(11)}(\pm \omega_0)
=\mathcal{G}^{(22)}(\pm \omega_0)
=
\frac{\omega_0}{4\pi}\,
\Big[ \coth(\pi\alpha\omega_0) \pm 1 \Big]\;.
\end{equation}
In the limit \(r_1=r_2\), \(\vartheta=0\), one has \(\chi_{12}\to 0\) and \eqref{crosscorr} reduces to \eqref{selfcorr}.

Substituting \eqref{selfcorr} and \eqref{crosscorr} into \eqref{Acoef} and \eqref{Bcoef} gives the Kossakowski coefficients.

Among them, the self-correlation coefficients (\(a = b\)):
\begin{equation}\label{selfAB}
A^{(11)} = A^{(22)} = \frac{\mu^2 \omega_0}{8\pi} \coth(\pi\alpha\omega_0), \qquad
B^{(11)} = B^{(22)} = \frac{\mu^2 \omega_0}{8\pi},
\end{equation}

And the cross-correlation coefficients (\(a \neq b\)):
\begin{align}
A^{(12)} = A^{(21)} &= \frac{\mu^2}{8\pi\alpha} \frac{\sin(\alpha\omega_0 \chi_{12})}{\sinh\chi_{12}} \coth(\pi\alpha\omega_0),\label{crossABa}\\
B^{(12)} = B^{(21)} &= \frac{\mu^2}{8\pi\alpha} \frac{\sin(\alpha\omega_0 \chi_{12})}{\sinh\chi_{12}}.\label{crossABb}
\end{align}

The effective geodesic parameter for the cross-correlations $\chi_{12}$ \eqref{chi} can be expressed in terms of the proper distance $d$ as
\begin{equation}\label{shortd:chiexact2}
\sinh\frac{\chi_{12}}{2}=\frac{1}{\sqrt{\gamma_{1}\gamma_{2}}}\sin\frac{d}{2\alpha},
\qquad
\chi_{12}(d)=2\operatorname{arcsinh}\!\Bigl[\frac{1}{\sqrt{\gamma_{1}\gamma_{2}}}\sin\frac{d}{2\alpha}\Bigr],
\end{equation}
valid for all \(0\le d\le\pi\alpha\). Inserting \eqref{shortd:chiexact2} into \eqref{crossABa}--\eqref{crossABb} gives the cross coefficients as exact functions of \(d\):
\begin{equation}\label{shortd:Aexact}
A^{(12)}(d)=\frac{\mu^{2}\omega_0}{8\pi}\coth(\pi\alpha\omega_0)\,f_{\rm dS}(d),
\qquad
B^{(12)}(d)=\frac{\mu^{2}\omega_0}{8\pi}\,f_{\rm dS}(d),
\end{equation}
with the modulation factor
\begin{equation}\label{shortd:fexact}
f_{\rm dS}(d)\equiv\frac{\sin(\alpha\omega_0\chi_{12})}{\alpha\omega_0\sinh\chi_{12}}
=\frac{\sin\Bigl[2\alpha\omega_0\operatorname{arcsinh}\Bigl(\dfrac{\sin(d/2\alpha)}{\sqrt{\gamma_{1}\gamma_{2}}}\Bigr)\Bigr]}
{2\alpha\omega_0\,\dfrac{\sin(d/2\alpha)}{\sqrt{\gamma_{1}\gamma_{2}}}\,
\sqrt{1+\dfrac{\sin^{2}(d/2\alpha)}{\gamma_{1}\gamma_{2}}}},
\end{equation}
where \(f_{\rm dS}(0)=1\) as expected.

\paragraph{Special case: atom \(1\) at the origin.}
Setting \(r_{1}=0\) gives \(\gamma_{1}=1\), \(\kappa_{1}=\alpha\), and \eqref{d} reduces to \(\cos(d/\alpha)=\gamma_{2}\).
The modulation factor \eqref{shortd:fexact} therefore takes the form
\begin{equation}\label{shortd:zerof}
f_{\rm dS}(d)
=\frac{\sin\bigl[\alpha\omega_0\,\chi_{12}(d)\bigr]}{\alpha\omega_0\tan(d/\alpha)}
=\frac{\sin\Bigl[\alpha\omega_0\operatorname{arcosh}\bigl(\sec\frac{d}{\alpha}\bigr)\Bigr]}
{\alpha\omega_0\tan\frac{d}{\alpha}}\;.
\end{equation}

Expanding \(f_{\rm dS}\) in orders of $\frac{d}{\alpha}$, we have
\begin{equation}\label{shortd:o0result}
f_{\rm dS}(d)=\Bigl[1-\frac{d^{2}}{6\alpha^{2}}+\mathcal O\Bigl(\frac{d^{4}}{\alpha^{4}}\Bigr)\Bigr]
\operatorname{sinc}\bigl[\alpha\omega_0\chi_{12}(d)\bigr]
\end{equation}
with
\begin{equation}\label{shortd:o0chi}
\chi_{12}=\frac{d}{\alpha}+\frac{1}{6}\Bigl(\frac{d}{\alpha}\Bigr)^3+\mathcal O\Bigl(\bigl(\tfrac{d}{\alpha}\bigr)^{5}\Bigr)\;.
\end{equation}
Keeping only the leading term in $d/\alpha$, we obtain $f_{\rm dS}(d)=\operatorname{sinc}(\omega_0d)$. Therefore the state-evolution coefficients become identical to those of two atoms with the same frequency $\omega_0$ in Minkowski spacetime at the Gibbons--Hawking temperature $T_{\mathrm{GH}}=\gamma_1T_1=\gamma_2T_2=\frac{1}{2\pi\alpha}$. 
\paragraph{Short-distance expansion at \(r_{1}\neq0\).}
For the three directions: outward radial direction, inward radial direction, and angular separation direction, the clock-rate factors of the second atom, in terms of \(d\), have the forms
\begin{align}
&\gamma_2^{\rm out}=\gamma_1\cos\frac{d}{\alpha}-\frac{r_1}{\alpha}\sin\frac{d}{\alpha}\;,\nonumber\\
&\gamma_2^{\rm in}=\gamma_1\cos\frac{d}{\alpha}+\frac{r_1}{\alpha}\sin\frac{d}{\alpha}\;,\nonumber\\
&\gamma_2^{\rm ang}=\gamma_1\;.
\end{align}
When the first atom is not too close to the cosmological horizon, $\gamma_1\gg1/(\alpha\omega_0)$, the modulation factor \eqref{shortd:fexact} can be expanded in powers of $d/\alpha$ for each direction as
\begin{align}
f^{\rm out}_{\rm dS}(d)&=\Bigl[1-\frac{d^{2}}{6\alpha^{2}\bigl(\gamma_{1}^{2}\cos\frac{d}{\alpha}-\frac{r_{1}\gamma_{1}}{\alpha}\sin\frac{d}{\alpha}\bigr)}\Bigr]\operatorname{sinc}\bigl(\alpha\omega_0\chi_{12}\bigr)+\mathcal O\Bigl(\bigl(\tfrac{d}{\alpha}\bigr)^{4}\Bigr),\label{shortd:e1fout}\\
f^{\rm in}_{\rm dS}(d)&=\Bigl[1-\frac{d^{2}}{6\alpha^{2}\bigl(\gamma_{1}^{2}\cos\frac{d}{\alpha}+\frac{r_{1}\gamma_{1}}{\alpha}\sin\frac{d}{\alpha}\bigr)}\Bigr]\operatorname{sinc}\bigl(\alpha\omega_0\chi_{12}\bigr)+\mathcal O\Bigl(\bigl(\tfrac{d}{\alpha}\bigr)^{4}\Bigr),\label{shortd:e1fin}\\
f^{\rm ang}_{\rm dS}(d)&=\Bigl[1-\frac{d^{2}}{6\alpha^{2}\gamma_{1}^{2}}\Bigr]\operatorname{sinc}\bigl(\alpha\omega_0\chi_{12}\bigr)+\mathcal O\Bigl(\bigl(\tfrac{d}{\alpha}\bigr)^{4}\Bigr),\label{shortd:e1fang}
\end{align}
with
\begin{align}
\chi^{\rm out}_{12}&=\frac{1}{\gamma_{1}}\frac{d}{\alpha}
 +\frac{r_{1}}{2\alpha\gamma_{1}^{2}}\Bigl(\frac{d}{\alpha}\Bigr)^{2}
 +\frac{2-\gamma_{1}^{2}}{6\gamma_{1}^{3}}\Bigl(\frac{d}{\alpha}\Bigr)^{3}
 +\mathcal O\Bigl(\bigl(\tfrac{d}{\alpha}\bigr)^{4}\Bigr),\label{shortd:chiout}\\
\chi^{\rm in}_{12}&=\frac{1}{\gamma_{1}}\frac{d}{\alpha}
 -\frac{r_{1}}{2\alpha\gamma_{1}^{2}}\Bigl(\frac{d}{\alpha}\Bigr)^{2}
 +\frac{2-\gamma_{1}^{2}}{6\gamma_{1}^{3}}\Bigl(\frac{d}{\alpha}\Bigr)^{3}
 +\mathcal O\Bigl(\bigl(\tfrac{d}{\alpha}\bigr)^{4}\Bigr),\label{shortd:chiin}\\
\chi^{\rm ang}_{12}&=\frac{1}{\gamma_{1}}\frac{d}{\alpha}
 -\frac{1+\gamma_{1}^{2}}{24\gamma_{1}^{3}}\Bigl(\frac{d}{\alpha}\Bigr)^{3}
 +\mathcal O\Bigl(\bigl(\tfrac{d}{\alpha}\bigr)^{5}\Bigr).\label{shortd:chiang}
\end{align}
The leading contributions of the three cases become the same:
\begin{align}
f_{\rm dS}(d)&=\operatorname{sinc}\Bigl(\frac{\omega_0d}{\gamma_{1}}\Bigr)\;.
\end{align}

When the first atom is close to the horizon, $\gamma_1=s/(\alpha\omega_0)$ with $s\ge0$, Eq.~\eqref{shortd:fexact} can be expanded in powers of $1/(\alpha\omega_0)$ as
\begin{equation}
f_{\rm dS}^{\rm out}\simeq
\frac{2s(s-\omega_0 d)}
{(\alpha\omega_0)\,(\omega_0 d)\sqrt{4s(s-\omega_0 d)+(\omega_0 d)^2}}\,
\sin\!\left[2\alpha\omega_0\,
\operatorname{arcsinh}\frac{\omega_0 d}{2\sqrt{s(s-\omega_0 d)}}\right],
\end{equation}

\begin{equation}
f_{\rm dS}^{\rm in}\simeq
\frac{2s(s+\omega_0 d)}
{(\alpha\omega_0)\,(\omega_0 d)\sqrt{4s(s+\omega_0 d)+(\omega_0 d)^2}}\,
\sin\!\left[2\alpha\omega_0\,
\operatorname{arcsinh}\frac{\omega_0 d}{2\sqrt{s(s+\omega_0 d)}}\right],
\end{equation}

\begin{equation}
f_{\rm dS}^{\rm ang}\simeq
\frac{2s^2}
{(\alpha\omega_0)\,(\omega_0 d)\sqrt{4s^2+(\omega_0 d)^2}}\,
\sin\!\left[2\alpha\omega_0\,
\operatorname{arcsinh}\frac{\omega_0 d}{2s}\right].
\end{equation}

We let
$
\omega_0d=\frac{p}{\alpha\omega_0}
$ with $p\geq0$.
Expanding the above equations in powers of $1/(\alpha\omega_0)$, the leading contributions for all three directions become
\begin{equation}
f_{\rm dS}^{\rm out}\simeq f_{\rm dS}^{\rm in}\simeq f_{\rm dS}^{\rm ang}
\simeq\operatorname{sinc}\Bigl(\frac{p}{s}\Bigr)
=\operatorname{sinc}\Bigl(\frac{\omega_0d}{\gamma_{1}}\Bigr)\;.
\end{equation}

\begin{figure}[htbp]
\includegraphics[height=3.1in, keepaspectratio]{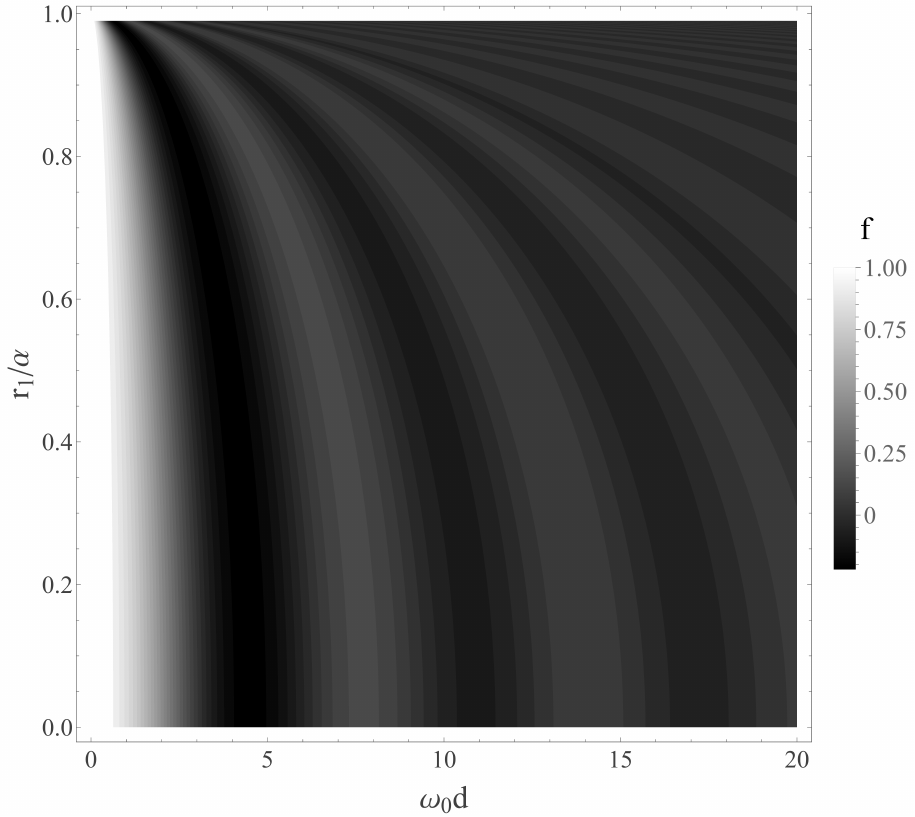}
\caption{ $f$ as function of $r_1/\alpha$ and $\omega_0d$.
}\label{p2}
\end{figure}

As a result, the dynamics of two near-zone atoms with separation $d$ and frequencies $\omega_1$, $\omega_2$ in de Sitter spacetime becomes identical to that of two atoms with the same frequency $\omega_0=\omega_1\gamma_1=\omega_2\gamma_2$ separated by the dilated distance $d/\gamma_1$ in Minkowski spacetime at the reduced temperature $\gamma_1T_1=\gamma_2T_2=T_{\mathrm{GH}}$. The equivalent Minkowski description thus does not use the local effective temperatures $T_1$ and $T_2$ and the separation $d$: its temperature is the Tolman-rescaled one $T_{\mathrm{GH}}$ and its separation is the dilated one $d/\gamma_1$. To show the entanglement generation zone in de Sitter spacetime, we plot the correlation dependent coefficient $f$ as functions of $r_1/\alpha$ and $\omega_0d$ in Fig.~(\ref{p2}).
Results show that $f$ decreases with the increase of separation $\omega_0d$ in an oscillatory manner. The decreasing rate increases with the increase of the radial position $r_1/\alpha$. When $r_1\rightarrow\alpha$, $f$ becomes zero for arbitrary finite separation $\omega_0d$, and therefore entanglement cannot be generated.

\section{Entanglement generation of the pair of atoms}
\begin{figure}[htbp]
\centering
\subfloat[$f=0.5$]{%
    \includegraphics[height=2.5in, keepaspectratio]{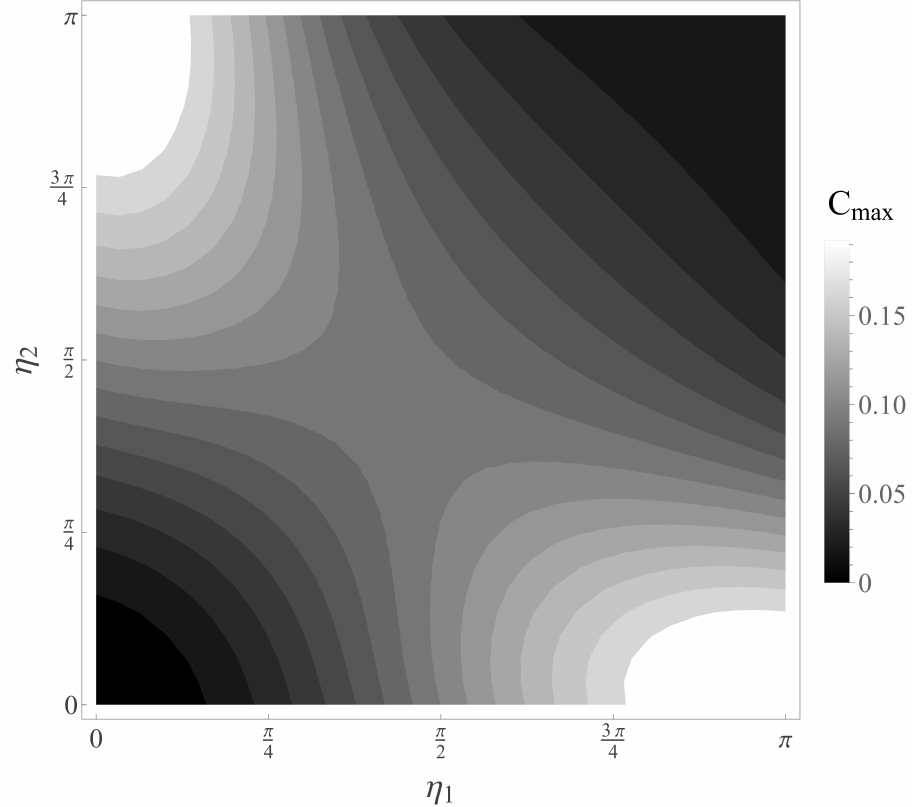}%
}%
\hfill
\subfloat[$f=0.9$]{%
    \includegraphics[height=2.5in, keepaspectratio]{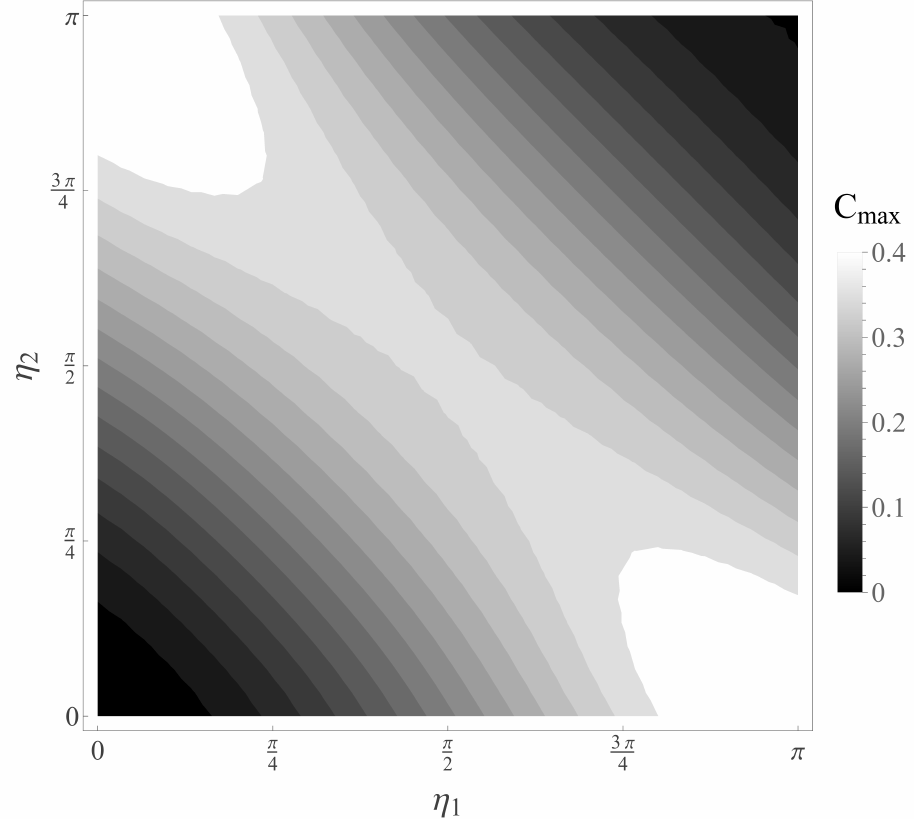}%
}%
\caption{$C_{\max}$ as a function of $\eta_1$ and $\eta_2$ for $f=0.5$, and $f=0.9$ respectively.}
\label{p3}
\end{figure}

For arbitrary initial separable state $|\psi\rangle=(\cos\frac{\eta_{1}}{2}|g\rangle+\sin\frac{\eta_{1}}{2}|e\rangle)
\otimes(\cos\frac{\eta_{2}}{2}|g\rangle+\sin\frac{\eta_{2}}{2}|e\rangle)$, the maximum concurrence can be evaluated over all initial states. As is shown in Fig.~(\ref{p3}), $|eg\rangle$ and $|ge\rangle$ are always the optimal initial states to achieve the largest generated entanglement.
For the optimal separable initial state $|eg\rangle$, the concurrence evolves as
\begin{equation}
C(t)=\frac12\Bigl(e^{-(1-f)\Gamma_0t}-e^{-(1+f)\Gamma_0t}\Bigr)\;,
\end{equation}
where $\Gamma_0=\mu^{2}\omega_0/(2\pi)$ is the single-atom spontaneous emission rate,
reaching its maximum
\begin{equation}
C_{\max}=\frac{f}{1+f}\Bigl(\frac{1-f}{1+f}\Bigr)^{\frac{1-f}{2f}}
\quad\text{at}\quad
\Gamma_0t_{opt}=\frac{1}{2f}\ln\frac{1+f}{1-f}.
\end{equation}
\begin{figure}[htbp]
\centering
\subfloat[$C_{\max}$]{%
    \includegraphics[height=2.1in, keepaspectratio]{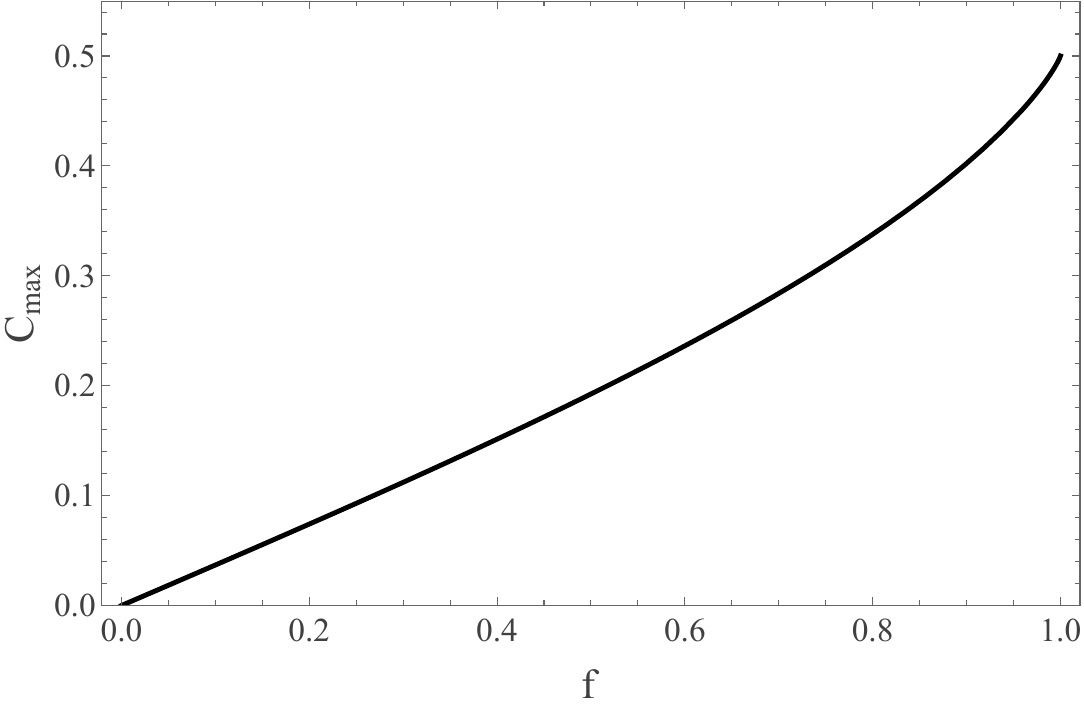}%
}%
\hfill
\subfloat[$\Gamma_0t_{opt}$]{%
    \includegraphics[height=2.1in, keepaspectratio]{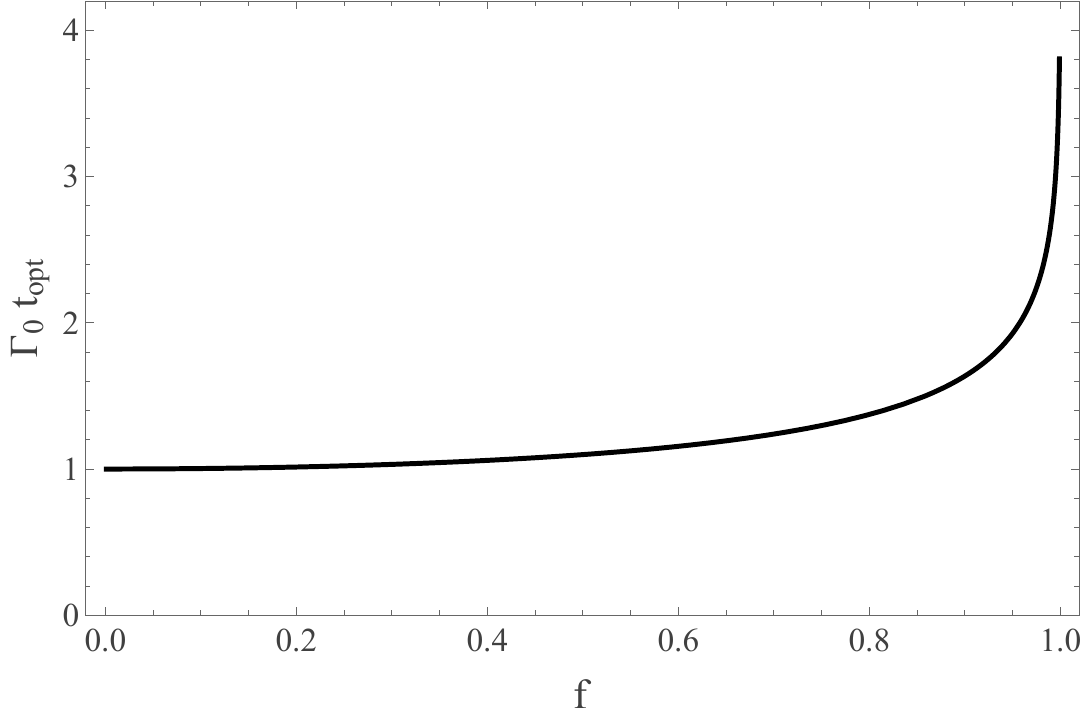}%
}%
\caption{$C_{\max}$ and $\Gamma_0t_{opt}$ as functions of $f$.}
\label{p4}
\end{figure}
In Fig.~\ref{p4} we plot the maximum concurrence $C_{\max}$ and the corresponding optimal time $\Gamma_0t_{\rm opt}$ as functions of $f$. Both $C_{\max}$ and $\Gamma_0t_{\rm opt}$ grow with $f$. The magnitude of the correlation-dependent coefficient $f$ indeed determines the magnitude of the concurrence.

\section{Conclusion}

In conclusion, we studied the dynamic evolution of two two-level atoms with different transition frequencies and different clock-rate factors coupled to a conformal massless scalar field in de Sitter invariant vacuum. Results show that, to maximize the concurrence of the indirect correlated state of the atoms generated by the field, the product of the frequency and the clock-rate factor of each atom should be the same as the coordinate frequency $\omega_0$ as $\omega_1\gamma_1=\omega_2\gamma_2=\omega_0$. The state evolution coefficients are calculated as function of proper spatial separation. In small separation condition $d\ll\alpha$, in which the generated correlation can not be neglected, the correlation-dependent coefficients in outward radial separation direction, inward radial separation direction and angular separation cases are calculated, and the major contribution in the three cases becomes the same. The dynamic behaviors of the atoms in such case are identical to two atoms with identical frequency $\omega_0$ and dilated separation distance $d/\gamma_1$ in Minkowski spacetime with Gibbons--Hawking temperature $T_{\mathrm{GH}}=\gamma_1T_1=\gamma_2T_2$. This shows that the de Sitter dynamics is not equivalent to the thermal Minkowski one at the same effective temperature and separation, but to one at the Tolman-rescaled temperature and the dilated separation.

The maximum correlation generation frequencies condition can be extended to other curved spacetime cases, and the present work also indicates the dynamical behavior of such atoms satisfying the frequencies condition can always be identical with that of proper atoms in Minkowski thermal state with clock-rate-dependent frequencies, separation and temperature.
\begin{acknowledgments}
This work was supported by the National Natural Science Foundation of China under Grants No. 12165003, the special funding of talent program in Guizhou province[GCC[2023]005].
\end{acknowledgments}


\end{document}